# The verifying reference decides which weather ensemble looks calibrated for warm extremes

Mohammad G. Torghabeh[1*], M. Reza Alizadeh[2,3]

[1]Grainger College of Engineering, University of Illinois at Urbana-Champaign, Urbana, Illinois, USA

[2]Department of Biosystems and Agricultural Engineering, Michigan State University, East Lansing, Michigan, USA

[3]Department of Civil and Environmental Engineering, Michigan State University, East Lansing, Michigan, USA

[*]Corresponding author email:mohammad.g.torghabeh@gmail.com

## Abstract

Weather ensembles are usually verified against a gridded analysis, but it remains unclear how much this choice affects the results for extremes. We evaluate warm extremes of 2 m temperature over the contiguous United States for GenCast and the ECMWF ensemble (IFS-ENS) in 2020, and for AIFS-ENS and IFS-ENS from July 2025 to May 2026. Each system is verified against reanalysis, the ECMWF analysis and station observations at the same locations and times. At a lead time of 1 day, the ratio of observed to predicted exceedances of the local 99th percentile changes by a factor of up to 1.7 between references for the same forecast. In 2025–26, IFS-ENS appears calibrated against its own analysis, but against stations it predicts 45% fewer exceedances than were observed. The data-driven systems predict more exceedances than IFS-ENS against every reference. However, the system that appears better calibrated depends on the reference, and each system appears better calibrated against the analysis related to it. For GenCast in 2020, the difference between the two analyses comes mainly from their thresholds and not from the observed exceedance rates. We recommend that such comparisons verify all systems against the same references, including stations, and report the source of the thresholds.

# 1. Introduction

Data-driven weather prediction has developed quickly in recent years. Neural networks trained on reanalysis now match or exceed the skill of physics-based models for most headline scores [1–6]. Ensemble systems have followed. GenCast [7] produces ensemble forecasts with a diffusion model, and the European Centre for Medium-Range Weather Forecasts (ECMWF) now runs the data-driven AIFS-ENS operationally alongside its physics-based ensemble, IFS-ENS [8,9]. Extremes are where forecasts have the most value, and for extremes the evidence is mixed. Data-driven models underestimated peak winds in Storm Ciarán [10] and the magnitudes of hot and windy extremes at longer lead times [11,12], and the physics-based HRES outperformed three data-driven models for events that broke previous records [13]. Models trained to minimise the mean squared error also tend to smooth out large departures [14]. However, a verification against about a thousand European stations found no general loss of skill in the tails, and the errors depended on the model [15]. New benchmarks for extreme weather are being developed to address these differences [16]. For users who choose an ensemble for warm extremes, it is therefore not clear which kind of system to trust.

The results of such comparisons depend on two choices, and the first concerns the score. Proper scores such as the continuous ranked probability score (CRPS) [17] can be insensitive to differences in tail behaviour [18]. When the evaluation is restricted to observed extremes, ordinary scores also become improper and can reward forecasts that hedge [19]. Weighted versions of these scores focus on the tail [20], and recent studies have used them to compare data-driven and physics-based models [21,22]. Allen et al. [23] proposed a diagnostic for the tail that asks two questions, whether extremes occur as often as the forecast predicts, and whether their magnitudes are correct once they occur. In this study, we use the first part, which is the ratio of observed to predicted exceedances of a high threshold.

The second choice concerns the verifying reference, which is the focus of this study. Each data-driven model is trained on a specific reanalysis, and each physics-based ensemble comes from the same system that produces its own analysis. A verifying reference that is related to one of the systems is therefore not neutral. Even so, the common practice is to verify each system against the analysis closest to it. For example, Price et al. [7] verified GenCast against ERA5 and IFS-ENS against HRES-fc0, each with thresholds from its own reference. Zhang et al. [13] tested this choice by evaluating the operational data-driven models against HRES-fc0 instead of ERA5, and found the same conclusions. Loveday and Hertneky [24] used station data for a similar reason, because biases in ERA5 may pass into the models trained on it and remain hidden when ERA5 is also used for evaluation. Other studies have also verified data-driven models against station observations [25–27]. More recently, Wessel et al. [28] verified several data-driven and physics-based ensembles against HRES-fc0, ERA5 and stations, with ERA5 thresholds for both analyses, and found that the results depend on the reference.

This concern is therefore known, but three questions remain open. It is not known how much the result for the same forecast changes when each reference uses its own thresholds and the same cases. It is also not known which conclusions stay the same when the reference changes, and whether the change comes from the thresholds or from the observed events. Here, we answer these questions for warm extremes of 2 m temperature over the contiguous United States (CONUS). We use two pairs of ensembles in two periods, three references in each period, and the same station locations and times for every reference.

# 2. Data and methods

## 2.1 Forecasts

The first period covers 2020 and compares GenCast (56 members) with IFS-ENS (50 members), using the WeatherBench 2 archive [29]. The second period covers forecasts initialized between 2 July 2025 and 11 May 2026 and compares AIFS-ENS with IFS-ENS (51 members each), using the ECMWF open data [30]. All forecasts are on a 0.25° grid, and we evaluate lead times of 24, 72 and 120 h. Each comparison between two systems uses only the initializations available for both of them.

## 2.2 References

Each period has two gridded references and one station reference. In 2020, the gridded references are ERA5 [31], the reanalysis on which GenCast was trained, with a grid spacing of about 31 km, and HRES-t0, the first step of the ECMWF high resolution forecast, at about 9 km. HRES-t0 is also called HRES-fc0, and it comes from the same system as IFS-ENS. In 2025–26, the gridded references are ARCO-ERA5, a continuously updated copy of ERA5, and the first step of IFS-ENS, taken as the ensemble mean at a lead time of zero. We restrict all gridded results to the 16,594 land cells between 25 and 50°N and between 125 and 67°W, including land in southern Canada and northern Mexico.

The station reference in 2020 consists of 1,398 stations of the Integrated Surface Database (ISD-Lite) [32] that reported at least 95% of hours in each year from 2016 to 2020. In 2025–26, it consists of 1,185 Automated Surface Observing System (ASOS) stations from the Iowa Environmental Mesonet [33], selected with a similar rule for each season and for the climatology years. ASOS stations usually report a few minutes before the hour. We therefore match each forecast valid time to the nearest report within 10 minutes, and we round report times to the hour both when the thresholds are fitted and when they are applied. Each station is paired with the nearest land cell, at a median distance of 10 km. Stations do not come from either forecast system, although many of them are assimilated into the analyses.

## 2.3 Thresholds

An exceedance is a value above the local q quantile for its location, day of year and hour. Each reference has its own thresholds, fitted from its own data in years that do not overlap with the evaluation, 2016 to 2019 for the first period and 2021 to 2024 for the second. The archive of the IFS-ENS first step is too short for this purpose, so this reference uses the ARCO-ERA5 thresholds. At each grid cell or station, and separately for each of the hours 00, 06, 12 and 18 UTC, the threshold on day of year $d$ is

$$t_q(d) = \beta_0 + \beta_1 \sin(\omega d) + \beta_2 \cos(\omega d) + \beta_3 \sin(2\omega d) + \beta_4 \cos(2\omega d) + c_q \tag{1}$$

where $\omega = 2\pi/365.25$, the coefficients $\beta_0$ to $\beta_4$ are estimated by quantile regression, and the offset $c_q$ sets the exceedance rate in the fitting years to $1 - q$. For stations, we use only the reports within 10 minutes of these four hours. A separate fit for each hour allows the daily cycle to change in size with the season, and Supplementary Section S12 shows why this matters. When the thresholds are fitted on three years and evaluated on the fourth, the exceedance rate at $q = 0.99$ is 1.2% to 2.7% (Supplementary Table S2). This increase is expected for a quantile estimated from a short record, and warming may also contribute. On the matched station samples (section 2.4), the observed exceedance rate at $q = 0.99$ in the evaluation periods is 1.5% to 1.6% in 2020 and 1.9% to 2.9% in 2025–26, depending on the reference. These higher rates need not affect forecasts and observations in the same way. We use $q = 0.99$ in the main text and report $q = 0.90$ and 0.95 in the Supplementary Information.

## 2.4 Occurrence ratio and paired contrasts

For $n$ cases with forecast distributions $F_i$, observations $y_i$ and thresholds $t_i$, the occurrence ratio is

$$r = \frac{\sum_{i=1}^{n} 1\{y_i > t_i\}}{\sum_{i=1}^{n} [1 - F_i(t_i)]} \tag{2}$$

which is the number of observed exceedances divided by the number of predicted exceedances. The predicted probability of each case is the fraction of members above the threshold. A value of r = 1 means that extremes occur as often as forecast, and a value above 1 means that they occur more often than forecast, so the forecast predicts too few of them. Because r compares totals over all cases, it measures the overall balance between observed and predicted exceedances and not the reliability of individual probabilities [34,35]. A ratio near 1 can therefore hide errors that cancel.

To compare the references on the same cases, we sample each gridded reference at the land cell nearest each station and at the time of each station observation. The forecast at that cell is then scored against the threshold and the observation of the gridded reference, so all references of a period use the same stations, times and forecasts. A case is kept only if it is available for both systems and all three references, which gives 802,247 station times in 2020 and 273,690 in 2025–26 at 24 h. On these cases, we compare a data-driven system A with IFS-ENS B in two ways, using natural logarithms. The frequency contrast, $\log(r_B/r_A)$, is positive when A predicts more exceedances than B. Both systems share the observations and thresholds, so this contrast equals the logarithm of the ratio of their mean predicted probabilities and does not depend on the observations. The calibration contrast, $|\log r_A| - |\log r_B|$, is negative when A is closer to r = 1. In 2020, we also score each system with the thresholds of one analysis and the observations of the other, to separate the role of the thresholds from that of the observed events.

## 2.5 Uncertainty and mean correction

Confidence intervals are percentile intervals from resampling blocks of 3 days of valid time [36]. For gridded results, each block contains all land cells, which keeps the dependence in space and between successive forecasts. For station results, we resample the blocks and the stations together, because all stations share the weather of a given day and each station also has its own systematic error. All systems and references of a period use the same resamples, so the contrasts have paired intervals. In simulations of calibrated forecasts, nominal 95% intervals excluded 1 in up to 8.6% of cases for temperature, while nominal 98% intervals excluded 1 in at most 4.0%. We therefore report 98% intervals throughout (Supplementary Methods). For multiple testing, we compute P values from the bootstrap distribution of log r, after widening it by the factor by which the bootstrap underestimated its spread in the simulations. We then apply the Benjamini–Hochberg procedure [37] at a false discovery rate of 5% within each family of results. After this correction, 55 of 72 gridded results and 26 of 36 station results remain significant in 2020, and 59 of 72 and 30 of 36 in 2025–26.

A bias in the whole forecast distribution also changes the number of predicted exceedances. To test how much of the station result this explains, we removed the mean error of the ensemble mean at each station and in each season from every member. We fitted this correction on odd months and tested it on even months, and then the reverse. The thresholds and observations do not change, so the change in r shows the part of the error that comes from the mean.

### 2.6 Wind and precipitation

Wind speed at 10 m is evaluated in 2020 against the same three references as temperature, with thresholds fitted in the same way. For 12 h precipitation in 2025–26, the reference is the MRMS MultiSensor QPE Pass 2 product [38], a radar estimate at 1 km resolution corrected with rain gauges. We average it to the 0.25° grid over the 13,018 land cells inside the United States, which is the area covered by the radar network. Both systems publish precipitation as an average rate over the previous forecast step, so we build 12 h totals by integrating the rates over all steps of each system.

## 3. Results

### 3.1 The same forecast gives different results against different references

On the same station locations and times, the occurrence ratio of the same forecast depends strongly on the reference (figure 1(c), (f)). In 2020, GenCast gives 0.82 [0.74, 0.91] against the stations, 0.94 [0.88, 0.99] against ERA5 and 0.54 [0.48, 0.60] against HRES-t0, and IFS-ENS gives 1.09 [0.93, 1.27], 1.23 [1.10, 1.38] and 0.94 [0.86, 1.02]. In 2025–26, IFS-ENS gives 1.80 [1.56, 2.15] against the stations and 1.54 [1.33, 1.81] against ARCO-ERA5, but 1.03 [0.97, 1.09] against its own first step. For AIFS-ENS, the three values are 1.14 [1.03, 1.25], 1.09 [1.02, 1.17] and 0.74 [0.65, 0.82], so its result lies on different sides of 1 for different references. Across the two periods, the ratio of the same forecast changes by a factor of up to 1.7 between references.

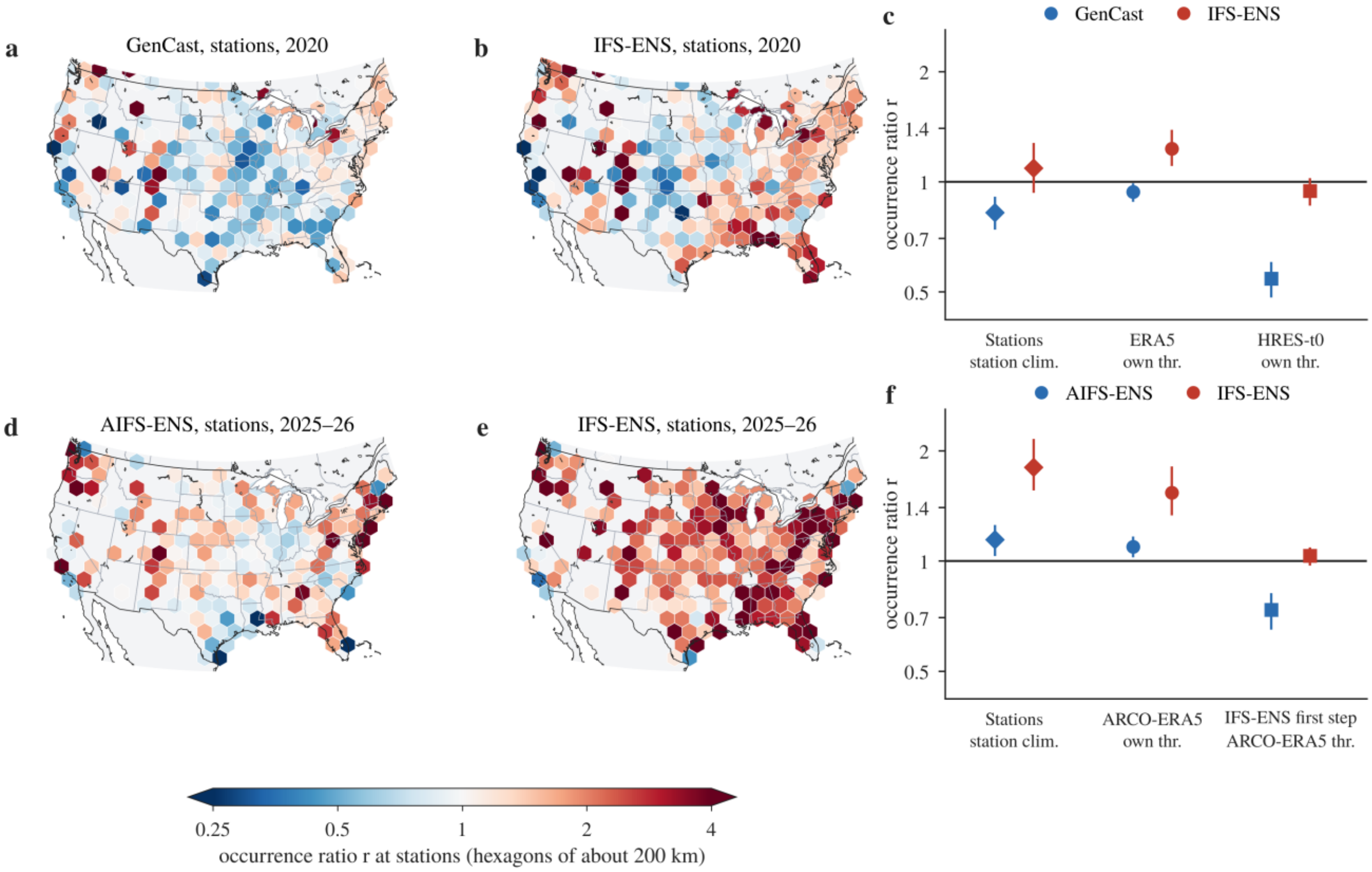

**Figure 1.** Occurrence ratio r of 2 m temperature at q = 0.99 and 24 h. (a), (b), (d), (e) Station ratio in hexagons of about 200 km for GenCast and IFS-ENS in 2020 and for AIFS-ENS and IFS-ENS in 2025–26. A hexagon is shown when it contains at least three stations and at least five observed or predicted exceedances. (c), (f) Ratio against every reference on the same station locations and times, with 98% intervals from resampling 3 day blocks and stations. The 2020 sample has 802,247 station times at 1,398 stations, and the 2025–26 sample has 273,690 station times at 1,185 stations. Values above 1 mean that the forecast predicts too few exceedances.

The underestimation by IFS-ENS in 2025–26 is not limited to a few stations. Observed exceedances are more frequent than predicted in 162 of the 173 hexagons, which cover most of the domain east of the Rocky Mountains (figure 1(e)). GenCast in 2020 shows the opposite error, with too many predicted exceedances in 120 of the 202 hexagons (figure 1(a)). These results do not depend on the choice of climatology years. When all thresholds are fitted again with one climatology year left out, no ratio in figure 1 changes by more than 0.09 (Supplementary Table S3).

### 3.2 The data-driven systems predict more extremes, but calibration depends on the reference

The frequency contrast is positive for every reference, every lead time and both periods (figure 2). GenCast and AIFS-ENS therefore always predict more warm extremes than IFS-ENS, by 20% to 73%, and 17 of the 18 intervals exclude zero. The exception is the 2020 stations at 120 h, where the lower limit is at zero. In 2025–26, the two gridded references give the same frequency contrast, because they share the ARCO-ERA5 thresholds.

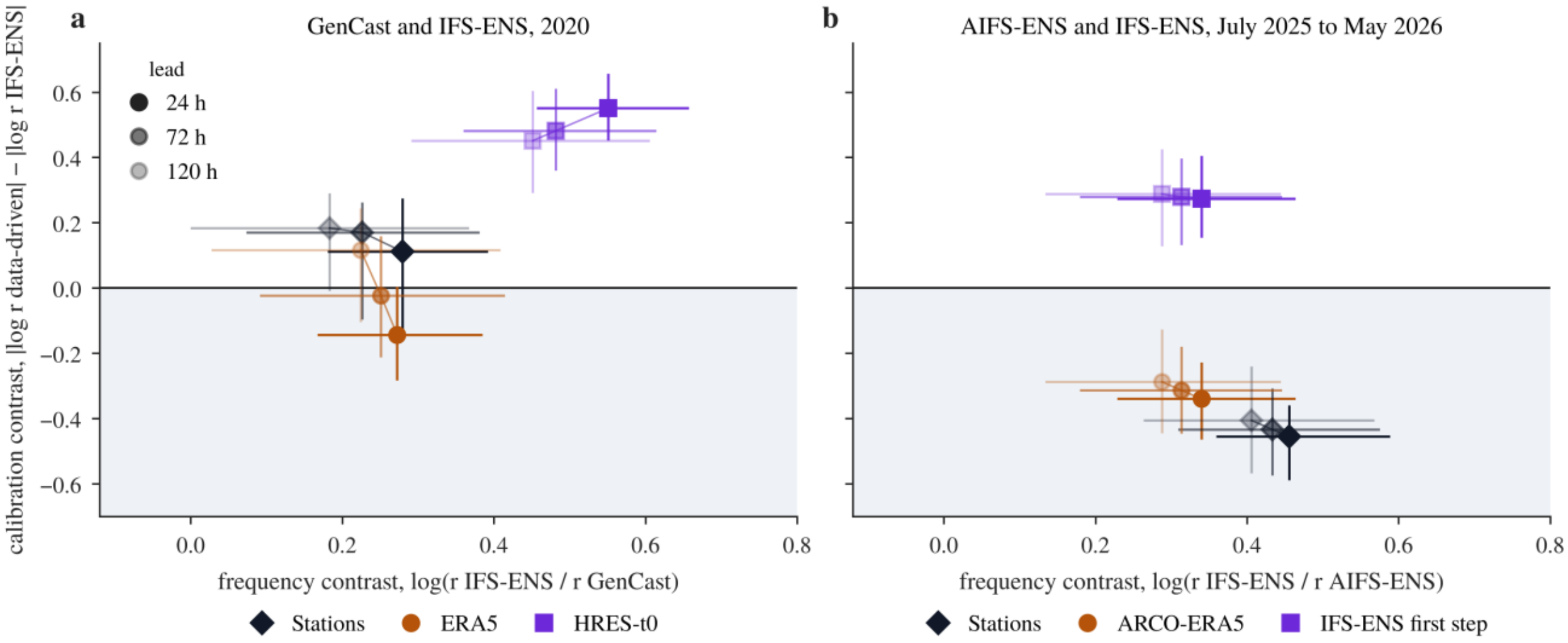

**Figure 2.** Frequency contrast and calibration contrast for every reference and lead time on the matched station samples. The horizontal axis is log(r IFS-ENS / r data-driven), which is positive when the data-driven system predicts more exceedances. The vertical axis is |log r data-driven| − |log r IFS-ENS|, which is negative (shaded area) when the data-driven system is closer to $r = 1$. The shade of each symbol marks the lead time, and the bars are paired 98% intervals. In (b), ARCO-ERA5 and the IFS-ENS first step share thresholds and therefore have the same frequency contrast.

The calibration contrast behaves differently and depends on the reference. In 2025–26, AIFS-ENS is closer to calibration against the stations and ARCO-ERA5 at all three lead times, while IFS-ENS is closer against its own first step. In 2020, IFS-ENS is closer against HRES-t0 at all lead times, and against the stations the difference is not resolved at any lead time. Against ERA5, the difference is also not resolved on the station sample, but over all land cells GenCast is closer, with 0.93 [0.87, 0.97] compared with 1.35 [1.24, 1.47] for IFS-ENS. In both periods, each system therefore appears better calibrated against the analysis related to it. A study that verified each system against its own analysis would find both systems close to calibration. The stations, however, show a clear difference in 2025–26 and no clear difference in 2020.

### 3.3 In 2020, the difference between the two analyses comes mainly from the thresholds

The occurrence ratio is the observed exceedance rate divided by the mean predicted probability, and in 2020 the two analyses disagree mainly about the second term. ERA5 exceeds its own thresholds 1.74% of the time and HRES-t0 exceeds its own 1.82% of the time, so the two analyses agree closely on how often exceedances occurred. The mean predicted probability of GenCast, however, is 1.88% with the ERA5 thresholds and 3.86% with the lower HRES-t0 thresholds. When both analyses use the ERA5 thresholds, as in Wessel et al. [28], the choice of observations has little effect, and the ratio changes from 0.93 to 0.88 for GenCast and from 1.35 to 1.28 for IFS-ENS (figure 3(a)). The large changes, to 0.47 and 0.87, appear when HRES-t0 is used with its own thresholds. Even so, the thresholds and the observations cannot be given separate shares, because the share of the thresholds in the GenCast change is 89% when they are replaced first and −16% when they are replaced second. Higher thresholds provide an additional check, because a threshold shift should have a larger relative effect further into the tail, and this is the case for both systems. The ratio of r against ERA5 to r against HRES-t0 increases from 1.32 [1.26, 1.39] at $q = 0.90$ to 1.96 [1.79, 2.18] at $q = 0.99$ for GenCast, and from 1.24 to 1.56 for IFS-ENS (figure 3(b)). In 2025–26, the two gridded references share the ARCO-ERA5 thresholds, so their difference comes from the observations. On the station samples, ARCO-ERA5 exceeds these thresholds 2.8% of the time and the IFS-ENS first step 1.9% of the time.

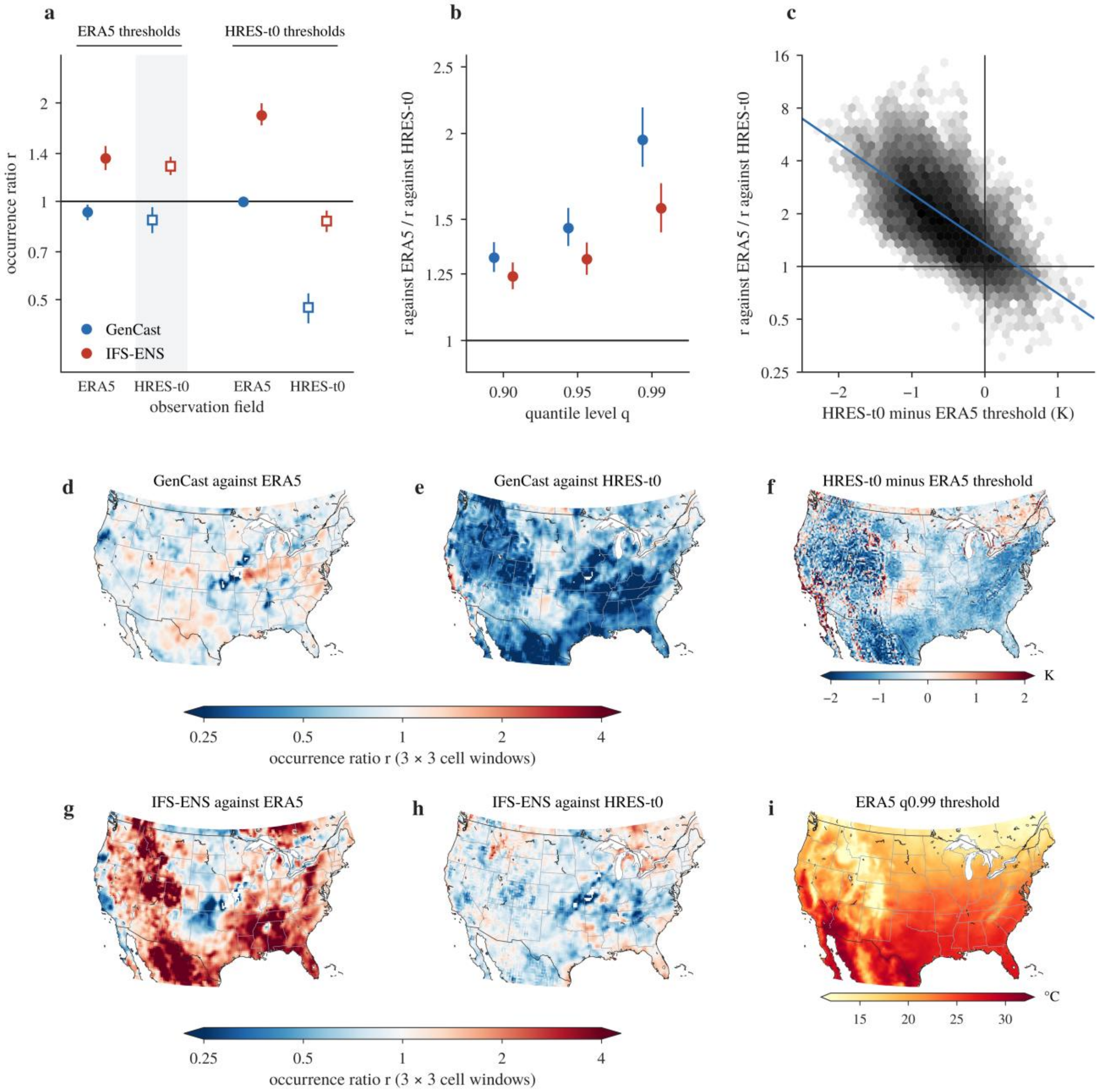

**Figure 3.** Thresholds and observations of the two analyses in 2020 at 24 h. (a) Occurrence ratio with the thresholds of one analysis and the observations of the same or the other analysis. The shaded column marks HRES-t0 observations with ERA5 thresholds, the setup of Wessel et al. [28]. (b) Ratio of r against ERA5 to r against HRES-t0 by quantile level, with paired 98% intervals over all land cells. (c) The same ratio for GenCast against the difference between the two thresholds, in windows of 3 × 3 cells, with a least squares line. (d), (e), (g), (h) Occurrence ratio in windows of 3 × 3 cells for each system and analysis, shown in grey where fewer than ten exceedances were observed and predicted. (f) HRES-t0 minus ERA5 threshold at q = 0.99. (i) ERA5 threshold at q = 0.99.

The mean threshold difference hides a large spatial variation. The HRES-t0 thresholds are lower than the ERA5 thresholds in 79% of the land cells, by 0.53 K on average, but the difference has a spatial standard deviation of 0.79 K, which is larger than the mean (figure 3(f)). We did not test why the thresholds differ. One possible reason is the additional surface assimilation step described by Rasp et al. [29], which is not included in HRES-fc0. Where the HRES-t0 threshold is lower, GenCast predicts more exceedances against HRES-t0, and its ratio against this reference falls. Across 16,516 smoothed land cells, the ratio of r against ERA5 to r against HRES-t0 nearly doubles for each kelvin by which the HRES-t0 threshold is lower, with a correlation of −0.65 (figure 3(c)). The maps of the occurrence ratio show the same pattern. GenCast has $r > 1$ in 25% of the smoothed cells against ERA5 and in 4% against HRES-t0 (figure 3(d), (e)), and IFS-ENS shows a similar pattern at a higher overall level (figure 3(g), (h)).

### 3.4 A mean bias explains much of the station result

The station ratios change strongly with the season (figure 4(a), (b)). IFS-ENS predicts too few exceedances in winter and spring of both periods, with ratios of 1.62 and 1.63 in 2020 and 2.47 and 1.83 in 2025–26. In summer 2020, it predicts too many, with 0.70 [0.57, 0.86]. GenCast predicts too many exceedances in every season of 2020 except winter. Over 2025–26, IFS-ENS predicted 3,568 fewer exceedances at stations than were observed, and almost all of this deficit built up from December onward (figure 4(f)). In 2020, GenCast predicted about 2,600 more exceedances than were observed, mostly between July and November.

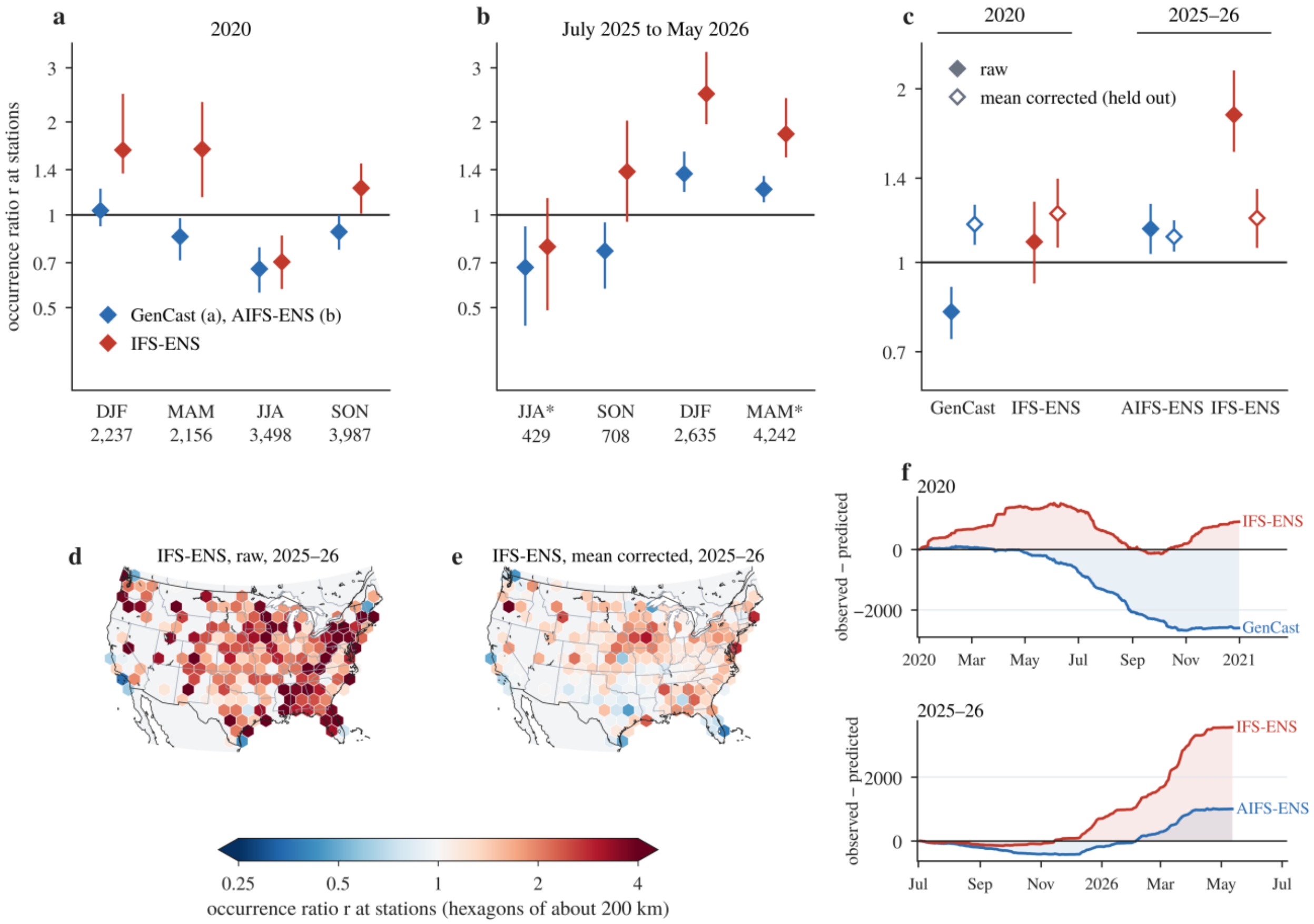

**Figure 4.** Station results at q = 0.99 and 24 h. (a), (b) Occurrence ratio by season, with the number of observed exceedances below each season. Stars mark the incomplete seasons of 2025–26 (July and August 2025, and 1 March to 12 May 2026). (c) Ratio before and after the correction of the mean error at each station and season, fitted on other months. (d), (e) IFS-ENS station ratio in 2025–26 before and after the correction. (f) Cumulative difference between observed and predicted station exceedances. Intervals are 98% intervals from resampling 3 day blocks and stations.

A cold bias contributes to this result. Against stations, the IFS-ENS ensemble mean is 0.28 K too cold in 2020 and 0.76 K too cold in 2025–26, compared with a warm bias of 0.19 K for GenCast and a cold bias of 0.17 K for AIFS-ENS. After the mean correction, the IFS-ENS ratio in 2025–26 falls from 1.80 to 1.19 [1.06, 1.34], and the median hexagon falls from 2.1 to 1.3 (figure 4(c)–(e)). Most of the 2025–26 error is therefore a mean bias. After the correction, all four systems predict too few warm extremes at stations, with ratios between 1.11 and 1.21 and intervals above 1, and this includes GenCast, whose ratio before the correction is 0.82. Because this remaining error appears in physics-based and data-driven systems and in both periods, it may be related to the difference between a point observation and a forecast on a 0.25° grid, but we did not test this on matched cases.

### 3.5 Wind and precipitation

For 10 m wind in 2020, the two analyses agree more closely than for temperature (table 1). IFS-ENS predicts more exceedances than GenCast against both ERA5 and HRES-t0, and GenCast is closer to calibration against both of them. The ratios of the same forecast still differ between the two analyses, from 0.88 to 1.03 for GenCast and from 0.59 to 0.80 for IFS-ENS. At stations, both ratios are above 1, with 1.57 for GenCast and 1.17 for IFS-ENS, although the IFS-ENS interval includes 1. We did not measure the representativeness error for wind, which is larger than for temperature, so we give these station results for reference only.

**Table 1.** Occurrence ratio r at q = 0.99 and 24 h for every variable, with 98% intervals. Gridded results use all land cells and station results use all stations. Values above 1 mean that the forecast predicts too few exceedances. † marks results that are not significant after the Benjamini–Hochberg correction within their family. Station values can differ slightly from figure 1 and section 3.1, which use the matched station samples and a separate bootstrap.

| Variable and period | Reference | Data-driven system | r data-driven | r IFS-ENS |
| --- | --- | --- | --- | --- |
| Temperature, 2020 | ERA5 | GenCast | 0.93 [0.87, 0.97] | 1.35 [1.24, 1.47] |
| Temperature, 2020 | HRES-t0 | GenCast | 0.47 [0.42, 0.52] | 0.87 [0.80, 0.93] |
| Temperature, 2020 | Stations | GenCast | 0.82 [0.74, 0.91] | 1.09 [0.92, 1.28] † |
| Temperature, 2025–26 | ARCO-ERA5 | AIFS-ENS | 1.15 [1.10, 1.22] | 1.82 [1.60, 2.21] |
| Temperature, 2025–26 | IFS-ENS first step | AIFS-ENS | 0.65 [0.57, 0.72] | 1.04 [1.00, 1.08] † |
| Temperature, 2025–26 | Stations | AIFS-ENS | 1.14 [1.03, 1.26] | 1.80 [1.55, 2.13] |
| Wind, 2020 | ERA5 | GenCast | 0.88 [0.84, 0.93] | 0.59 [0.55, 0.63] |
| Wind, 2020 | HRES-t0 | GenCast | 1.03 [0.98, 1.08] † | 0.80 [0.77, 0.84] |
| Wind, 2020 | Stations | GenCast | 1.57 [1.23, 2.05] | 1.17 [0.94, 1.47] † |
| Precipitation, 2025–26 | MRMS area mean | AIFS-ENS | 0.88 [0.81, 0.95] | 0.77 [0.72, 0.83] |
| Precipitation, 2025–26 | MRMS nearest pixel | AIFS-ENS | 0.89 [0.82, 0.97] | 0.79 [0.73, 0.86] |

For 12 h precipitation in 2025–26, both systems predict too many heavy precipitation events against MRMS at q = 0.99 (table 1). This domain average hides a change of sign between regions, and the radar reference is itself uncertain in the western regions, where radar coverage is poor [39] (Supplementary Section S13 and Figure S3).

# 4. Discussion

Our results show that an occurrence ratio describes a forecast together with the reference used to verify it. On the same cases, the ratio of the same forecast changed by a factor of up to 1.7 between references. In 2025–26, IFS-ENS appeared calibrated against its own first step, while against stations it predicted 45% fewer exceedances than were observed. An evaluation against the analysis related to a system did not reveal an error of this kind.

Not every conclusion depends on the reference, however. The system that predicts more extremes was the same for every reference, lead time and period, because two systems verified against the same reference differ only in their predicted probabilities. The system that is closer to calibration was not the same. Each system appeared better calibrated against the analysis related to it, and this applies to the physics-based ensemble as much as to the data-driven ones. The ordering of predicted frequencies can therefore be taken from any single reference, while a comparison of calibration needs a reference that is not related to either system. Stations are the natural choice for this purpose, with the limitations discussed below.

In 2020, the difference between the two analyses came mainly from their thresholds. The observed exceedance rates of ERA5 and HRES-t0 agree closely, but their thresholds differ by a field whose spatial standard deviation is larger than its mean. This field explains much of the spatial pattern of the change in the occurrence ratio. Users can therefore map the difference between the thresholds of two references in their region before they compare forecasts. The way the thresholds are fitted also matters. A model that ignores the change of the daily cycle with the season gave correct annual rates but wrong seasonal rates, and it changed the IFS-ENS ratio at the 2020 stations from 1.09 to 1.29 (Supplementary Section S12). Threshold fields should therefore be checked by season and hour before they are used.

These results add to those of Wessel et al. [28], who found that the results depend on the reference when ERA5 thresholds are used for both analyses. In our 2020 data, this setup gave results close to those against ERA5, and the large changes appeared when each analysis used its own thresholds. Both designs are reasonable, but they measure different things. Wessel et al. also used event scores such as the Brier score and the threshold weighted CRPS, which reward forecasts that predict the right events. The occurrence ratio compares only total counts and does not check whether predicted and observed exceedances occur in the same cases. This may explain part of the difference between the two studies, but we did not test it. Reporting which design was used, together with the reference for each system, would make published comparisons easier to interpret.

Post-processing [40,41] is unlikely to remove the dependence on the reference. Quantile mapping fitted against one analysis and evaluated on other months brought the temperature ratio to within 0.06 of 1 against that analysis in all four cases (Supplementary Table S6). However, each correction can only adjust the forecast toward the reference used to fit it, so post-processing may carry the choice of reference into the corrected forecast. We did not test this across references, and the same may apply to tail calibration enforced during training [42].

Several aspects of the study design limit these conclusions. Station results include representativeness error [43], because a point observation contains variability that a forecast on a grid cannot represent. After the mean correction, observed exceedances are 11% to 21% more frequent than predicted for all four systems, which is consistent with this effect, but we did not correct for it. Many stations are also assimilated into the analyses, so the station reference is not fully independent of them. The two periods use different data-driven systems, and the second period covers ten months. Finally, the main analysis covers one variable and one region. For wind, the two analyses agree on both contrasts, so the reversal of the calibration contrast is so far a result for temperature.

More generally, our results have implications for how ensembles are compared for extremes. We suggest that such comparisons verify every system against every reference, include a station reference, and report the source of the thresholds. They should also report separately which system predicts more extremes and which system is better calibrated, because only the first of these is robust to the choice of reference in these comparisons. For users who choose an ensemble for warm extremes, a claim that one system is better calibrated should therefore be checked against stations before it guides the choice.

## Data availability

All input data are public. WeatherBench 2 forecasts and ERA5 are available from gs://weatherbench2, ECMWF open data forecasts from dynamical.org, ARCO-ERA5 from Google Cloud, ISD-Lite from NOAA NCEI, ASOS reports from the Iowa Environmental Mesonet, and MRMS from the NOAA Open Data Dissemination program. The code is archived at Zenodo (https://doi.org/10.5281/zenodo.24810611).

## Conflict of interests

The authors declare no conflicts of interest.

## Acknowledgements

MRA was supported by the AgBio-Resiliency grant RA101159, through Michigan State University.

## References

1. Lam, R. et al. Learning skillful medium-range global weather forecasting. Science 382, 1416–1421 (2023).

2. Bi, K. et al. Accurate medium-range global weather forecasting with 3D neural networks. Nature 619, 533–538 (2023).

3. Chen, L. et al. FuXi: a cascade machine learning forecasting system for 15-day global weather forecast. npj Clim. Atmos. Sci. 6, 190 (2023).

4. Kochkov, D. et al. Neural general circulation models for weather and climate. Nature 632, 1060–1066 (2024).

5. Bodnar, C. et al. A foundation model for the Earth system. Nature 641, 1180–1187 (2025).

6. Ben Bouallègue, Z. et al. The rise of data-driven weather forecasting: a first statistical assessment of machine learning-based weather forecasts in an operational-like context. Bull. Am. Meteorol. Soc. 105, E864–E883 (2024).

7. Price, I. et al. Probabilistic weather forecasting with machine learning. Nature 637, 84–90 (2025).

8. Lang, S. et al. AIFS - ECMWF’s data-driven forecasting system. Preprint at https://doi.org/10.48550/arXiv.2406.01465 (2024).

9. Lang, S. et al. AIFS-CRPS: ensemble forecasting using a model trained with a loss function based on the continuous ranked probability score. npj Artif. Intell. 2, 18 (2026).

10. Charlton-Perez, A. J. et al. Do AI models produce better weather forecasts than physics-based models? A quantitative evaluation case study of Storm Ciarán. npj Clim Atmos Sci 7, 93 (2024).

11. Olivetti, L. & Messori, G. Do data-driven models beat numerical models in forecasting weather extremes? A comparison of IFS HRES, Pangu-Weather, and GraphCast. Geosci. Model Dev. 17, 7915–7962 (2024).

12. Olivetti, L. & Messori, G. Advances and prospects of deep learning for medium-range extreme weather forecasting. Geosci. Model Dev. 17, 2347–2358 (2024).

13. Zhang, Z., Fischer, E., Zscheischler, J. & Engelke, S. Physics-based models outperform AI weather forecasts of record-breaking extremes. Sci. Adv. 12, eaec1433 (2026).

14. Bonavita, M. On some limitations of current machine learning weather prediction models. Geophys. Res. Lett. 51, e2023GL107377 (2024).

15. Gabler, M. V. et al. Do AI weather models miss extremes? Preprint at https://doi.org/10.48550/arXiv.2608.09972 (2026).

16. McGovern, A. et al. Extreme Weather Bench: a framework and benchmark for evaluation of high-impact weather. Preprint at https://doi.org/10.48550/arXiv.2605.01126 (2026).

17. Gneiting, T. & Raftery, A. E. Strictly proper scoring rules, prediction, and estimation. J. Am. Stat. Assoc. 102, 359–378 (2007).

18. Brehmer, J. R. & Strokorb, K. Why scoring functions cannot assess tail properties. Electron. J. Stat. 13, 4015–4034 (2019).

19. Lerch, S., Thorarinsdottir, T. L., Ravazzolo, F. & Gneiting, T. Forecaster’s dilemma: extreme events and forecast evaluation. Stat. Sci. 32, 106–127 (2017).

20. Gneiting, T. & Ranjan, R. Comparing density forecasts using threshold- and quantile-weighted scoring rules. J. Bus. Econ. Stat. 29, 411–422 (2011).

21. Gneiting, T. et al. Probabilistic measures afford fair comparisons of AIWP and NWP model output. Artif. Intell. Earth Syst. 5 (2026).

22. Biegert, T., Allen, S., Alber, A. & Lerch, S. Towards fair comparisons of AI- and physics-based weather models for extreme events via the weighted potential CRPS. Preprint at https://doi.org/10.48550/arXiv.2606.21170 (2026).

23. Allen, S., Koh, J., Segers, J. & Ziegel, J. Tail calibration of probabilistic forecasts. J. Am. Stat. Assoc. 120, 2796–2808 (2025).

24. Loveday, N. & Hertneky, T. Evaluating extreme precipitation forecasts: a threshold-weighted, spatial verification approach for comparing an AI weather prediction model against a high-resolution NWP model. Geosci. Model Dev. 19, 10651 (2026).

25. Jin, W. et al. WeatherReal: a benchmark based on in-situ observations for evaluating weather models. Preprint at https://doi.org/10.48550/arXiv.2409.09371 (2024).

26. Gupta, A., Sheshadri, A. & Suri, D. MAUSAM: an observations-focused assessment of global AI weather prediction models during the South Asian monsoon. J. Adv. Model. Earth Syst. 18, e2025MS005568 (2026).

27. Bremnes, J. B., Nipen, T. N. & Seierstad, I. A. Evaluation of forecasts by a global data-driven weather model with and without probabilistic post-processing at Norwegian stations. Nonlinear Process. Geophys. 31, 247–257 (2024).

28. Wessel, J. B., Spuler, F., Ferro, C. A. T., Kretschmer, M. & Sippel, S. Probabilistic AI models outperform numerical weather prediction models on record breaking heat extremes. Preprint at https://arxiv.org/abs/2610.20519 (2026).

29. Rasp, S. et al. WeatherBench 2: a benchmark for the next generation of data-driven global weather models. J. Adv. Model. Earth Syst 16, e2023MS004019 (2024).

30. dynamical.org. ECMWF IFS ENS forecast, 15 day, 0.25 degree, and ECMWF AIFS ENS forecast. Data catalog, https://dynamical.org/catalog/ (accessed 13 November 2026).

31. Hersbach, H. et al. The ERA5 global reanalysis. Q. J. R. Meteorol. Soc. 146, 1999–2049 (2020).

32. Smith, A., Lott, N. & Vose, R. The Integrated Surface Database: Recent developments and partnerships. Bull. Am. Meteorol. Soc. 92, 704–708 (2011).

33. Iowa Environmental Mesonet. ASOS/AWOS network archive. Iowa State University, Department of Agronomy. https://mesonet.agron.iastate.edu (accessed 2026).

34. Gneiting, T., Balabdaoui, F. & Raftery, A. E. Probabilistic forecasts, calibration and sharpness. J. R. Stat. Soc. B 69, 243–268 (2007).

35. Hamill, T. M. Interpretation of rank histograms for verifying ensemble forecasts. Mon. Weather Rev. 129, 550–560 (2001).

36. Owen, A. B. The pigeonhole bootstrap. Ann. Appl. Stat. 1, 386–411 (2007).

37. Benjamini, Y. & Hochberg, Y. Controlling the false discovery rate: a practical and powerful approach to multiple testing. J. R. Stat. Soc. B 57, 289–300 (1995).

38. Zhang, J. et al. Multi-Radar Multi-Sensor (MRMS) quantitative precipitation estimation: initial operating capabilities. Bull. Am. Meteorol. Soc. 97, 621–638 (2016).

39. Martinaitis, S. M. et al. A physically based multisensor quantitative precipitation estimation approach for gap-filling radar coverage. J. Hydrometeorol. 21, 1485–1511 (2020).

40. Vannitsem, S. et al. Statistical postprocessing for weather forecasts: review, challenges, and avenues in a big data world. Bull. Am. Meteorol. Soc. 102, E681–E699 (2021).

41. Gneiting, T., Raftery, A. E., Westveld, A. H. & Goldman, T. Calibrated probabilistic forecasting using ensemble model output statistics and minimum CRPS estimation. Mon. Weather Rev. 133, 1098–1118 (2005).

42. Wessel, J. B., Schillinger, M., Kwasniok, F. & Allen, S. Enforcing tail calibration when training probabilistic forecast models. Int. J. Forecast. 42, 1336–1356 (2026).

43. Janjić, T. et al. On the representation error in data assimilation. Q. J. R. Meteorol. Soc. 144, 1257–1278 (2018).

# Supplementary Information

## Supplementary Methods

### S1. Forecast systems and periods

The first period covers the calendar year 2020 and compares GenCast, a diffusion model trained on ERA5, with the operational ECMWF ensemble (IFS-ENS). The GenCast forecasts are the 2020 forecasts of the WeatherBench 2 archive, initialized at 00 and 12 UTC every day, with 56 members at 0.25° resolution. According to the WeatherBench 2 documentation and the GenCast paper, they come from the 0.25° model trained on ERA5 from 1979 to 2019 and start from ERA5, not from the HRES analysis used by the operational version. The archive itself contains no metadata on the model version or the initial conditions. IFS-ENS forecasts in 2020 were produced with IFS Cycle 46r1 until 30 June 2020 and with Cycle 47r1 after that date. The archive contains 50 IFS-ENS members, without the control member.

The second period uses forecasts initialized between 2 July 2025 and 11 May 2026, so that the last forecast at 24 h verifies at 00 UTC on 12 May 2026. It compares AIFS-ENS, the data-driven ECMWF ensemble, with IFS-ENS, both with 51 members at 0.25° and both from the dynamical.org archives of the ECMWF open data. All forecasts of this period were produced with IFS Cycle 49r1. The two periods use different data-driven systems because their archives do not overlap, so only IFS-ENS can be compared across periods.

All comparisons between systems use only the start times available for both systems. In 2020, this common set contains 580, 593 and 599 start times for temperature at 24, 72 and 120 h. In 2025–26, all 315 IFS-ENS start times are included in the AIFS-ENS archive, and 314, 312 and 310 of them verify within the period at the three lead times.

### S2. Domain and reference datasets

All fields were restricted to the box between 25 and 50°N and between 125 and 67°W on the native 0.25° grid. Of the 23,533 grid cells in this box, 6,939 are over water, including the Great Lakes. Because stations can only observe land, we mask water cells, and every gridded result uses the 16,594 land cells. The box also contains 3,577 land cells in southern Canada and northern Mexico, which are included in the gridded results but contain no stations.

In 2020, the gridded references are ERA5, with a resolution of about 31 km, and HRES-t0, the first step of the ECMWF high resolution forecast, with a resolution of about 9 km. HRES-t0 is also called HRES-fc0. In 2025–26, the WeatherBench 2 copy of ERA5 is not available, so we use ARCO-ERA5, a continuously updated cloud copy of ERA5. The second gridded reference in 2025–26 is the first step of IFS-ENS, taken as the ensemble mean at lead time zero. Its archive starts with the evaluation period and is too short to fit a climatology, so it uses the ARCO-ERA5 thresholds.

## S3. Stations and matching

In 2020, we use 1,398 stations of the Integrated Surface Database (ISD-Lite) that reported at least 95% of hours in each year from 2016 to 2020. ISD-Lite reports on the hour, so observations were matched exactly to the forecast valid times. In 2025–26, we use the Iowa Environmental Mesonet archive of ASOS reports, which is updated continuously. Station identifiers of the two sources were matched with the NCEI station history file. A station is included in a seasonal result if it reported at least 95% of the hours of that season and had 95% completeness in at least two of the four climatology years. This admits 1,186 stations, of which 1,185 have matched cases at 24 h.

ASOS stations usually report at about 55 minutes past the hour. We match each forecast valid time to the nearest report within 10 minutes. In an earlier version of this analysis, the thresholds were fitted with the hour of each report, so that a report at 23:55 counted as hour 23, while they were applied at the verification hour. This mismatch of about one hour was corrected by rounding every report time to the nearest hour, both when fitting and when applying the thresholds. With the earlier fit, the $q = 0.99$ threshold at 00 UTC was exceeded 3.5% of the time on average, compared with 1.2% after the correction. The correction changed the 2025–26 station ratio of IFS-ENS at 24 h from 1.63 to 1.65, because forecasts and observations were compared with the same threshold in both cases. The fit for each hour described below changed it further to 1.80.

Each station is paired with the nearest land cell by great circle distance. The median distance is 10.0 km. Restricting the candidates to land avoids pairing coastal and lakeshore stations with a water cell.

## S4. Thresholds

An exceedance is a value above the local q quantile for its location, day of year and hour. At each grid cell or station, and separately for each hour of the day, the threshold is

$$t_q(d) = \beta_0 + \beta_1 \sin(\omega d) + \beta_2 \cos(\omega d) + \beta_3 \sin(2\omega d) + \beta_4 \cos(2\omega d) + c_q \tag{S1}$$

where $d$ is the day of year and $\omega = 2\pi/365.25$. The coefficients $\beta_0$ to $\beta_4$ are estimated by quantile regression, solved by iteratively reweighted least squares, over the climatology years. The offset $c_q$ is the q quantile of the residuals in the fitting years, so that the exceedance rate in these years equals $1 - \mathrm{q}$. Gridded references are available every 6 h, so they give four separate fits. Stations use only reports within 10 minutes of 00, 06, 12 and 18 UTC, which also gives four fits. We fit the thresholds on 2016 to 2019 for the first period and on 2021 to 2024 for the second, so the fitting years never overlap with the evaluation.

In practice, we implement this model with a single design that multiplies each annual term by each daily term (25 columns). With data at four fixed hours, this design is the same as a separate fit for each hour. The earlier version of this analysis used an intercept plus annual and daily harmonics added together (nine columns), which assumes that the daily cycle has the same size in every season. Supplementary Table S2 shows that this assumption failed. At 00 and 12 UTC, the earlier model gave exceedance rates from 0.15% to 2.4% across seasons, while the fit for each hour gives 0.77% to 1.26% in the fitting years. When the thresholds are fitted on three of the four years and evaluated on the fourth, the rates are 1.2% to 2.7%. This increase is expected, because a quantile estimated from a short record is exceeded more often in new data, and possibly also because the climate warmed. It need not affect forecasts and observations in the same way. Supplementary Table S3 shows that the ratios of figure 1 change by at most 0.09 when each climatology year is left out in turn.

## S5. Forecast distributions

Ensemble forecasts are converted to forecast distributions using the empirical distribution of the members. The predicted exceedance probability of a case is therefore the fraction of members above the threshold. We do not use kernel smoothing, which places probability above the largest member and therefore increases the predicted exceedance probability.

## S6. Matched station samples and paired contrasts

To compare references on the same cases, we sample each gridded reference at the land cell nearest each station and at the valid time of each station observation. The forecast at that cell is scored against the threshold and observation of the gridded reference, while the station result uses the station threshold and observation. A case is kept only if it is available for both systems and all three references of its period. This gives 802,247, 816,136 and 818,946 station times at 24, 72 and 120 h in 2020, and 273,690, 271,903 and 270,117 in 2025–26.

For a data-driven system A and IFS-ENS B, the frequency contrast is $\log(r_B/r_A)$ and the calibration contrast is $|\log r_A| - |\log r_B|$, with natural logarithms. When the two systems share the observations and thresholds, the frequency contrast equals the logarithm of the ratio of their mean predicted probabilities, so it does not depend on the observations.

## S7. Thresholds and observations of the two analyses

In 2020, we score each system with the four combinations of the ERA5 or HRES-t0 thresholds and the ERA5 or HRES-t0 observations. The predicted probability depends only on the thresholds, and the observed exceedance rate depends on both. We tried to split the difference between the two analyses into a part due to the thresholds and a part due to the observations, by replacing one at a time. For GenCast, the share of the thresholds is 89% when they are replaced first and −16% when they are replaced second, so the split is not meaningful. We therefore report all four combinations (figure 3(a)).

## S8. Confidence intervals and multiple testing

Confidence intervals for r are percentile intervals of the bootstrap distribution of log r, from resampling blocks of 3 days of valid time. For gridded results, each block contains all land cells of the start times in 3 consecutive days, which keeps both the spatial dependence and the dependence between successive forecasts. For station results, we resample the 3 day blocks and the stations together, because all stations share the weather of a given day and each station also has its own systematic behaviour. For paired contrasts, all systems and references of a period use the same resamples.

We checked the coverage of these intervals with 500 simulations of calibrated forecasts for each variable, using Gaussian random fields on the land domain with the measured spatial and temporal decorrelation scales and 4,000 bootstrap samples. Nominal 95% intervals excluded 1 in 8.4% of the samples for gridded temperature and in 8.6% for station temperature, and in 5.0% to 5.2% for wind. Nominal 98% intervals excluded 1 in at most 4.0% of the samples in every setting, so their actual coverage is at least 96%. We therefore report nominal 98% intervals throughout. We did not run this check for the paired contrasts, whose intervals may have a different coverage, especially when either ratio is near 1.

For multiple testing, we compute a P value from the bootstrap distribution of log r with a normal approximation, after widening its standard deviation by a factor of 1.21. This is the factor by which the bootstrap underestimated the spread of log r for gridded temperature, the least favourable setting in the simulations. We then apply the Benjamini–Hochberg procedure at a false discovery rate of 5% within each family. In 2020, 55 of 72 gridded results and 26 of 36 station results remain significant. In 2025–26, 59 of 72 gridded results, 30 of 36 station results and all 36 precipitation results remain significant. Supplementary Table S1 marks the temperature results that do not remain significant.

## S9. Mean correction

For each station and season, we compute the mean error of the ensemble mean against the station observations and subtract it from every member. The correction is fitted on odd months and applied to even months, and then the reverse, so that it is never fitted on the months where it is applied. The occurrence ratio after the correction uses the same thresholds and observations as before.

## S10. Post-processing

We tested three corrections fitted against each gridded reference in 2020. The mean shift subtracts from every member the mean error of the ensemble mean at that grid cell and season. Quantile mapping is fitted for each season over all grid cells together, on anomalies from the local $q = 0.95$ threshold, at 40 quantiles, with linear extrapolation beyond the outermost quantiles. The tail splice fits a generalized Pareto distribution to the observed excesses and one to the member excesses above the local $q = 0.95$ threshold for each season, after dividing each excess by the local difference between the $q = 0.99$ and $q = 0.95$ thresholds. It then maps each member excess from the member distribution to the observed distribution at the same probability. Each correction is fitted on the odd months and evaluated on the even months, and then the reverse. The CRPS is computed from the ensemble in its energy form, and Supplementary Table S6 gives the results.

### S11. Precipitation

For precipitation, we use the MRMS MultiSensor QPE Pass 2 product, a radar estimate at 1 km resolution corrected with rain gauges, accumulated over 12 h. MRMS fields are averaged to the 0.25° grid, and cells with no valid pixel are set to missing. We also keep the nearest native pixel as a point sample. Precipitation is evaluated over the 13,018 land cells inside the United States, because MRMS covers only the US radar network. IFS-ENS and AIFS-ENS publish precipitation as an average rate over the previous forecast step, so we reconstruct 12 h totals by integrating the rates over all native steps of each system (3 h for IFS-ENS and 6 h for AIFS-ENS). We do not use ERA5 precipitation as a reference, because it tends to underestimate the highest observed totals.

## Supplementary Results

### S12. Sensitivity to the threshold model

For comparison, we fitted each threshold with one model that added an annual cycle and a daily cycle. This model assumes that the daily cycle has the same size in every season. At $q = 0.99$, its exceedance rate in the fitting years ranged from 0.15% to 2.4% across seasons at 00 and 12 UTC (Supplementary Figure S4(a)). The pattern was the same for every reference, with rates that were too high in summer at 00 UTC and in winter at 12 UTC, and too low in winter at 00 UTC and in summer at 12 UTC. With a separate fit for each hour, the rate stays between 0.77% and 1.26% for every reference, season and hour (Supplementary Figure S4(b)).

This change did not affect the forecasts or the observations, but it changed the station results (Supplementary Figure S4(c)). At 24 h, the IFS-ENS ratio at the 2020 stations fell from 1.29 [1.12, 1.50] to 1.09 [0.92, 1.28], so the underestimation in 2020 is no longer resolved. The GenCast ratio fell from 0.92 to 0.82, and the IFS-ENS ratio in 2025–26 rose from 1.65 to 1.80. The threshold model alone can therefore change a station ratio by about 0.2. Over a whole year, the two models give similar mean rates, so this problem does not appear in an annual check and can be seen only by season and hour.

### S13. Precipitation by region

For 12 h precipitation in 2025–26, both systems predict too many heavy precipitation events against MRMS (Supplementary Table S8). At $q = 0.99$, the ratio is 0.88 for AIFS-ENS and 0.77 for IFS-ENS. This domain average hides a change of sign between regions (Supplementary Figure S3). Both systems predict too many events in the Great Basin and the northern Rocky Mountains, with ratios between 0.48 and 0.58, and too few in the southern Plains, the Midwest and the Southeast, with ratios between 1.23 and 1.86. In the two western regions, where radar coverage is poor, the q = 0.99 of 12 h totals from rain gauges is 52% and 78% of the MRMS value, compared with 68% to 89% in the other three regions. The reference itself is therefore uncertain where the forecast errors are largest.

## Supplementary Tables

**Table S1.** Occurrence ratio r of 2 m temperature for every system, reference, quantile level and lead time, with 98% intervals. Gridded results use all land cells and station results use all stations, so the values differ slightly from those of the matched samples in figures 1 and 2. † marks results that are not significant after the Benjamini–Hochberg correction within their family.

| Period | System | Reference | q | 24 h | 72 h | 120 h |
| --- | --- | --- | --- | --- | --- | --- |
| 2020 | GenCast | ERA5 | 0.90 | 0.98 [0.96, 1.00] † | 0.95 [0.92, 0.98] | 0.92 [0.88, 0.96] |
| 2020 | GenCast | ERA5 | 0.95 | 0.96 [0.94, 0.99] | 0.93 [0.89, 0.97] | 0.89 [0.84, 0.94] |
| 2020 | GenCast | ERA5 | 0.99 | 0.93 [0.87, 0.97] | 0.88 [0.82, 0.93] | 0.83 [0.75, 0.92] |
| 2020 | GenCast | HRES-t0 | 0.90 | 0.74 [0.71, 0.78] | 0.73 [0.69, 0.76] | 0.72 [0.68, 0.75] |
| 2020 | GenCast | HRES-t0 | 0.95 | 0.66 [0.62, 0.70] | 0.65 [0.61, 0.69] | 0.64 [0.59, 0.68] |
| 2020 | GenCast | HRES-t0 | 0.99 | 0.47 [0.42, 0.52] | 0.47 [0.42, 0.52] | 0.47 [0.41, 0.52] |
| 2020 | GenCast | Stations | 0.90 | 0.91 [0.88, 0.95] | 0.90 [0.87, 0.94] | 0.86 [0.82, 0.91] |
| 2020 | GenCast | Stations | 0.95 | 0.89 [0.84, 0.94] | 0.88 [0.83, 0.93] | 0.84 [0.78, 0.89] |
| 2020 | GenCast | Stations | 0.99 | 0.82 [0.74, 0.91] | 0.82 [0.73, 0.91] | 0.77 [0.69, 0.87] |
| 2020 | IFS-ENS | ERA5 | 0.90 | 1.28 [1.22, 1.34] | 1.25 [1.18, 1.32] | 1.20 [1.12, 1.27] |
| 2020 | IFS-ENS | ERA5 | 0.95 | 1.31 [1.24, 1.39] | 1.28 [1.18, 1.37] | 1.20 [1.10, 1.31] |
| 2020 | IFS-ENS | ERA5 | 0.99 | 1.35 [1.24, 1.47] | 1.26 [1.12, 1.44] | 1.18 [1.02, 1.35] |
| 2020 | IFS-ENS | HRES-t0 | 0.90 | 1.03 [1.00, 1.06] † | 1.01 [0.97, 1.06] † | 0.99 [0.92, 1.05] † |
| 2020 | IFS-ENS | HRES-t0 | 0.95 | 1.00 [0.96, 1.04] † | 0.97 [0.91, 1.03] † | 0.94 [0.87, 1.02] † |
| 2020 | IFS-ENS | HRES-t0 | 0.99 | 0.87 [0.80, 0.93] | 0.83 [0.75, 0.91] | 0.80 [0.70, 0.91] |
| 2020 | IFS-ENS | Stations | 0.90 | 1.14 [1.07, 1.23] | 1.11 [1.02, 1.20] | 1.05 [0.96, 1.16] † |
| 2020 | IFS-ENS | Stations | 0.95 | 1.14 [1.04, 1.26] | 1.09 [0.97, 1.22] † | 1.02 [0.90, 1.16] † |
| 2020 | IFS-ENS | Stations | 0.99 | 1.09 [0.92, 1.28] † | 1.03 [0.83, 1.25] † | 0.93 [0.74, 1.16] † |
| 2025–26 | AIFS-ENS | ARCO-ERA5 | 0.90 | 1.09 [1.07, 1.11] | 1.10 [1.07, 1.12] | 1.08 [1.03, 1.12] |
| 2025–26 | AIFS-ENS | ARCO-ERA5 | 0.95 | 1.11 [1.09, 1.14] | 1.12 [1.08, 1.15] | 1.10 [1.04, 1.15] |
| 2025–26 | AIFS-ENS | ARCO-ERA5 | 0.99 | 1.15 [1.10, 1.22] | 1.15 [1.09, 1.21] | 1.13 [1.04, 1.22] |
| 2025–26 | AIFS-ENS | IFS-ENS first step | 0.90 | 0.72 [0.68, 0.75] | 0.72 [0.68, 0.76] | 0.71 [0.65, 0.76] |
| 2025–26 | AIFS-ENS | IFS-ENS first step | 0.95 | 0.69 [0.64, 0.73] | 0.69 [0.64, 0.74] | 0.68 [0.61, 0.74] |
| 2025–26 | AIFS-ENS | IFS-ENS first step | 0.99 | 0.65 [0.57, 0.72] | 0.65 [0.57, 0.73] | 0.64 [0.53, 0.74] |
| 2025–26 | AIFS-ENS | Stations | 0.90 | 1.08 [1.03, 1.13] | 1.08 [1.02, 1.14] | 1.06 [0.99, 1.14] † |
| 2025–26 | AIFS-ENS | Stations | 0.95 | 1.10 [1.03, 1.17] | 1.10 [1.02, 1.18] | 1.07 [0.98, 1.17] † |
| 2025–26 | AIFS-ENS | Stations | 0.99 | 1.14 [1.03, 1.26] | 1.13 [1.01, 1.25] | 1.10 [0.96, 1.23] † |
| 2025–26 | IFS-ENS | ARCO-ERA5 | 0.90 | 1.51 [1.43, 1.60] | 1.49 [1.41, 1.58] | 1.46 [1.37, 1.55] |
| 2025–26 | IFS-ENS | ARCO-ERA5 | 0.95 | 1.63 [1.51, 1.78] | 1.63 [1.50, 1.79] | 1.59 [1.45, 1.74] |
| 2025–26 | IFS-ENS | ARCO-ERA5 | 0.99 | 1.82 [1.60, 2.21] | 1.85 [1.62, 2.26] | 1.80 [1.55, 2.21] |
| 2025–26 | IFS-ENS | IFS-ENS first step | 0.90 | 0.99 [0.97, 1.01] † | 0.98 [0.94, 1.02] † | 0.96 [0.90, 1.01] † |
| 2025–26 | IFS-ENS | IFS-ENS first step | 0.95 | 1.01 [0.98, 1.04] † | 1.01 [0.96, 1.06] † | 0.98 [0.91, 1.04] † |
| 2025–26 | IFS-ENS | IFS-ENS first step | 0.99 | 1.04 [1.00, 1.08] † | 1.06 [0.99, 1.12] † | 1.03 [0.92, 1.12] † |
| 2025–26 | IFS-ENS | Stations | 0.90 | 1.42 [1.33, 1.53] | 1.39 [1.28, 1.50] | 1.36 [1.24, 1.49] |
| 2025–26 | IFS-ENS | Stations | 0.95 | 1.56 [1.42, 1.73] | 1.51 [1.35, 1.69] | 1.45 [1.28, 1.64] |
| 2025–26 | IFS-ENS | Stations | 0.99 | 1.80 [1.55, 2.13] | 1.75 [1.47, 2.09] | 1.65 [1.35, 2.00] |

**Table S2.** Exceedance rate (%) of the q = 0.99 temperature thresholds at 00 and 12 UTC by season, for the previous threshold model (annual and daily cycles added together) and the fit for each hour used in this study. The target is 1.00. Rates are given in the fitting years and in the year left out of the fit, averaged over the four years. For IEM ASOS, the previous model already uses report times rounded to the hour.

| Reference | Threshold model | Sample | 00 UTC DJF | MAM | JJA | SON | 12 UTC DJF | MAM | JJA | SON | Range |
|---|---|---|---|---|---|---|---|---|---|---|---|
| ERA5 | previous | fitting years | 0.45 | 1.17 | 1.69 | 0.72 | 2.10 | 0.42 | 0.26 | 1.32 | 0.26 to 2.10 |
| ERA5 | previous | year left out | 0.66 | 1.82 | 2.44 | 1.23 | 2.45 | 0.65 | 0.48 | 1.78 | 0.48 to 2.45 |
| ERA5 | per hour | fitting years | 1.03 | 0.77 | 1.00 | 1.24 | 1.03 | 0.79 | 0.99 | 1.23 | 0.77 to 1.24 |
| ERA5 | per hour | year left out | 1.75 | 1.49 | 1.75 | 2.16 | 1.40 | 1.22 | 1.53 | 1.84 | 1.22 to 2.16 |
| HRES-t0 | previous | fitting years | 0.42 | 1.12 | 1.76 | 0.73 | 2.01 | 0.46 | 0.28 | 1.34 | 0.28 to 2.01 |
| HRES-t0 | previous | year left out | 0.59 | 1.77 | 2.62 | 1.24 | 2.40 | 0.74 | 0.55 | 1.91 | 0.55 to 2.62 |
| HRES-t0 | per hour | fitting years | 1.00 | 0.79 | 1.00 | 1.26 | 1.01 | 0.79 | 0.99 | 1.24 | 0.79 to 1.26 |
| HRES-t0 | per hour | year left out | 1.57 | 1.49 | 1.81 | 2.19 | 1.41 | 1.33 | 1.64 | 1.92 | 1.33 to 2.19 |
| ISD-Lite stations | previous | fitting years | 0.59 | 1.47 | 1.80 | 0.69 | 2.11 | 0.37 | 0.15 | 0.99 | 0.15 to 2.11 |
| ISD-Lite stations | previous | year left out | 0.77 | 1.99 | 2.57 | 1.05 | 2.38 | 0.51 | 0.28 | 1.27 | 0.28 to 2.57 |
| ISD-Lite stations | per hour | fitting years | 1.08 | 0.86 | 0.98 | 1.22 | 1.10 | 0.83 | 1.00 | 1.20 | 0.83 to 1.22 |
| ISD-Lite stations | per hour | year left out | 1.61 | 1.48 | 1.83 | 2.01 | 1.41 | 1.25 | 1.54 | 1.68 | 1.25 to 2.01 |
| ARCO-ERA5 | previous | fitting years | 0.32 | 1.11 | 1.67 | 0.93 | 2.39 | 0.50 | 0.36 | 0.86 | 0.32 to 2.39 |
| ARCO-ERA5 | previous | year left out | 0.50 | 1.70 | 2.86 | 1.51 | 2.87 | 0.81 | 0.73 | 1.21 | 0.50 to 2.87 |
| ARCO-ERA5 | per hour | fitting years | 1.07 | 0.83 | 1.09 | 1.06 | 1.03 | 0.85 | 1.13 | 1.03 | 0.83 to 1.13 |
| ARCO-ERA5 | per hour | year left out | 1.72 | 1.52 | 2.31 | 1.91 | 1.45 | 1.36 | 2.05 | 1.56 | 1.36 to 2.31 |
| IEM ASOS stations | previous | fitting years | 0.41 | 1.39 | 2.01 | 0.83 | 2.14 | 0.46 | 0.18 | 0.84 | 0.18 to 2.14 |
| IEM ASOS stations | previous | year left out | 0.64 | 2.13 | 3.74 | 1.43 | 2.59 | 0.78 | 0.52 | 1.18 | 0.52 to 3.74 |
| IEM ASOS stations | per hour | fitting years | 1.02 | 0.95 | 1.17 | 1.03 | 1.01 | 0.96 | 1.17 | 1.03 | 0.95 to 1.17 |
| IEM ASOS stations | per hour | year left out | 1.71 | 1.80 | 2.70 | 1.91 | 1.42 | 1.59 | 2.19 | 1.63 | 1.42 to 2.70 |

**Table S3.** Occurrence ratio on the matched station samples at q = 0.99 and 24 h when all thresholds are fitted with one climatology year left out. The years left out are 2016 to 2019 for 2020 and 2021 to 2024 for 2025–26, in order.

| Period | System | Reference | All years | Without first year | Without second year | Without third year | Without fourth year |
|---|---|---|---|---|---|---|---|
| 2020 | GenCast | Stations | 0.82 [0.74, 0.91] | 0.82 [0.73, 0.90] | 0.84 [0.76, 0.92] | 0.83 [0.75, 0.90] | 0.82 [0.73, 0.90] |
| 2020 | GenCast | ERA5 | 0.94 [0.88, 0.99] | 0.93 [0.88, 0.98] | 0.94 [0.89, 0.99] | 0.96 [0.91, 1.01] | 0.94 [0.89, 0.99] |
| 2020 | GenCast | HRES-t0 | 0.54 [0.48, 0.61] | 0.55 [0.50, 0.61] | 0.57 [0.51, 0.64] | 0.56 [0.50, 0.62] | 0.54 [0.48, 0.60] |
| 2020 | IFS-ENS | Stations | 1.09 [0.94, 1.28] | 1.08 [0.91, 1.25] | 1.12 [0.97, 1.31] | 1.08 [0.92, 1.24] | 1.07 [0.92, 1.25] |
| 2020 | IFS-ENS | ERA5 | 1.23 [1.10, 1.38] | 1.23 [1.11, 1.36] | 1.24 [1.11, 1.40] | 1.25 [1.11, 1.39] | 1.24 [1.11, 1.39] |
| 2020 | IFS-ENS | HRES-t0 | 0.94 [0.86, 1.03] | 0.95 [0.87, 1.03] | 0.97 [0.88, 1.04] | 0.93 [0.85, 1.00] | 0.94 [0.86, 1.02] |
| 2025–26 | AIFS-ENS | Stations | 1.14 [1.04, 1.26] | 1.15 [1.06, 1.27] | 1.14 [1.04, 1.24] | 1.13 [1.03, 1.24] | 1.13 [1.03, 1.23] |
| 2025–26 | AIFS-ENS | ARCO-ERA5 | 1.09 [1.02, 1.17] | 1.09 [1.02, 1.15] | 1.08 [1.02, 1.16] | 1.10 [1.04, 1.18] | 1.09 [1.02, 1.16] |
| 2025–26 | AIFS-ENS | IFS-ENS step 0 | 0.74 [0.65, 0.81] | 0.75 [0.67, 0.82] | 0.74 [0.66, 0.82] | 0.70 [0.61, 0.78] | 0.74 [0.65, 0.82] |
| 2025–26 | IFS-ENS | Stations | 1.80 [1.54, 2.13] | 1.75 [1.55, 2.04] | 1.71 [1.49, 2.02] | 1.79 [1.55, 2.12] | 1.75 [1.54, 2.04] |
| 2025–26 | IFS-ENS | ARCO-ERA5 | 1.54 [1.33, 1.81] | 1.50 [1.32, 1.75] | 1.48 [1.29, 1.73] | 1.60 [1.38, 1.88] | 1.51 [1.32, 1.76] |
| 2025–26 | IFS-ENS | IFS-ENS step 0 | 1.03 [0.97, 1.09] | 1.04 [0.98, 1.09] | 1.02 [0.96, 1.07] | 1.02 [0.95, 1.08] | 1.02 [0.96, 1.08] |

**Table S4.** Paired contrasts on the matched station samples at q = 0.99, with 98% intervals. The frequency contrast is $\log(r_{\mathrm{IFS-ENS}}/r_{\mathrm{data-driven}})$ and is positive when the data-driven system predicts more exceedances. The calibration contrast is $|\log r_{\mathrm{data-driven}}| - |\log r_{\mathrm{IFS-ENS}}|$ and is negative when the data-driven system is closer to r = 1. The data-driven system is GenCast in 2020 and AIFS-ENS in 2025–26.

| Period | Reference | Lead | Frequency contrast | Calibration contrast |
| --- | --- | --- | --- | --- |
| 2020 | Stations | 24 h | +0.28 [+0.18, +0.39] | +0.11 [-0.14, +0.28] |
| 2020 | ERA5 | 24 h | +0.27 [+0.17, +0.39] | -0.14 [-0.28, +0.00] |
| 2020 | HRES-t0 | 24 h | +0.55 [+0.46, +0.66] | +0.55 [+0.45, +0.66] |
| 2020 | Stations | 72 h | +0.23 [+0.07, +0.38] | +0.17 [-0.10, +0.26] |
| 2020 | ERA5 | 72 h | +0.25 [+0.09, +0.41] | -0.02 [-0.21, +0.16] |
| 2020 | HRES-t0 | 72 h | +0.48 [+0.36, +0.61] | +0.48 [+0.36, +0.61] |
| 2020 | Stations | 120 h | +0.18 [-0.00, +0.37] | +0.18 [-0.01, +0.29] |
| 2020 | ERA5 | 120 h | +0.22 [+0.03, +0.41] | +0.12 [-0.10, +0.24] |
| 2020 | HRES-t0 | 120 h | +0.45 [+0.29, +0.60] | +0.45 [+0.29, +0.60] |
| 2025–26 | Stations | 24 h | +0.46 [+0.36, +0.59] | -0.46 [-0.59, -0.36] |
| 2025–26 | ARCO-ERA5 | 24 h | +0.34 [+0.23, +0.46] | -0.34 [-0.46, -0.23] |
| 2025–26 | IFS-ENS first step | 24 h | +0.34 [+0.23, +0.46] | +0.27 [+0.15, +0.41] |
| 2025–26 | Stations | 72 h | +0.43 [+0.31, +0.57] | -0.43 [-0.57, -0.31] |
| 2025–26 | ARCO-ERA5 | 72 h | +0.31 [+0.18, +0.45] | -0.31 [-0.45, -0.18] |
| 2025–26 | IFS-ENS first step | 72 h | +0.31 [+0.18, +0.45] | +0.28 [+0.13, +0.40] |
| 2025–26 | Stations | 120 h | +0.41 [+0.26, +0.57] | -0.41 [-0.57, -0.24] |
| 2025–26 | ARCO-ERA5 | 120 h | +0.29 [+0.13, +0.45] | -0.29 [-0.44, -0.13] |
| 2025–26 | IFS-ENS first step | 120 h | +0.29 [+0.13, +0.45] | +0.29 [+0.13, +0.43] |

**Table S5.** Station occurrence ratio of 2 m temperature at q = 0.99 and 24 h by season, for the whole period before and after the mean correction, with 98% intervals. The mean error is the mean of the ensemble mean minus the observation at 24 h. * marks the incomplete seasons of 2025–26. These values use all stations and can differ slightly from those in the main text, which use the matched station samples and a separate bootstrap.

| Period | System | DJF | MAM | JJA | SON | All, raw | All, mean corrected | Mean error (K) |
| --- | --- | --- | --- | --- | --- | --- | --- | --- |
| 2020 | GenCast | 1.03 [0.92, 1.22] | 0.85 [0.71, 0.97] | 0.67 [0.56, 0.78] | 0.88 [0.77, 1.00] | 0.82 [0.74, 0.91] | 1.16 [1.07, 1.26] | +0.19 |
| 2020 | IFS-ENS | 1.62 [1.36, 2.47] | 1.63 [1.14, 2.32] | 0.70 [0.57, 0.86] | 1.22 [1.01, 1.47] | 1.08 [0.92, 1.27] | 1.21 [1.06, 1.40] | −0.28 |
| 2025–26 | AIFS-ENS | 1.36 [1.19, 1.60] | 1.21 [1.10, 1.34]* | 0.68 [0.44, 0.92]* | 0.76 [0.58, 0.94] | 1.14 [1.03, 1.26] | 1.11 [1.04, 1.18] | −0.17 |
| 2025–26 | IFS-ENS | 2.46 [1.97, 3.37] | 1.83 [1.53, 2.39]* | 0.79 [0.49, 1.13]* | 1.38 [0.95, 2.02] | 1.80 [1.55, 2.15] | 1.19 [1.06, 1.34] | −0.76 |

**Table S6.** Occurrence ratio at q = 0.99 and 24 h in 2020 before and after three corrections, each fitted against the reference shown and evaluated on other months. The change in CRPS relative to the raw forecast is given in brackets.

| Variable | Reference | System | Raw r | Mean shift | Quantile mapping | Tail splice |
| --- | --- | --- | --- | --- | --- | --- |
| Temperature | ERA5 | GenCast | 0.93 | 0.93 (-0.5%) | 1.01 (-0.2%) | 0.95 (-0.0%) |
| Temperature | ERA5 | IFS-ENS | 1.35 | 0.97 (-16.1%) | 1.05 (-9.1%) | 1.31 (-0.0%) |
| Temperature | HRES-t0 | GenCast | 0.47 | 0.65 (-13.7%) | 0.98 (-7.8%) | 0.68 (-1.8%) |
| Temperature | HRES-t0 | IFS-ENS | 0.87 | 0.84 (-9.1%) | 1.00 (-0.7%) | 1.02 (-0.2%) |
| Wind | ERA5 | GenCast | 0.88 | 0.87 (-1.5%) | 0.94 (-0.4%) | 0.97 (-0.0%) |
| Wind | ERA5 | IFS-ENS | 0.59 | 0.68 (-4.2%) | 1.03 (-1.7%) | 0.76 (-0.8%) |
| Wind | HRES-t0 | GenCast | 1.03 | 0.98 (-8.8%) | 0.90 (-2.0%) | 1.14 (-0.0%) |
| Wind | HRES-t0 | IFS-ENS | 0.80 | 0.80 (-4.7%) | 0.99 (-0.9%) | 0.95 (-0.2%) |

**Table S7.** Occurrence ratio of 10 m wind speed in 2020, with 98% intervals. Station results use 996 aviation stations that passed checks of the observed wind distribution. We did not measure the representativeness error for wind, so the station results for wind are given for reference only.

| System | Reference | q | 24 h | 72 h | 120 h |
| --- | --- | --- | --- | --- | --- |
| GenCast | ERA5 | 0.90 | 0.97 [0.96, 0.98] | 0.97 [0.95, 1.00] | 0.95 [0.90, 1.00] |
| GenCast | ERA5 | 0.95 | 0.95 [0.93, 0.96] | 0.95 [0.91, 0.98] | 0.93 [0.86, 1.01] |
| GenCast | ERA5 | 0.99 | 0.88 [0.84, 0.93] | 0.88 [0.82, 0.95] | 0.88 [0.77, 0.99] |
| GenCast | HRES-t0 | 0.90 | 1.14 [1.12, 1.15] | 1.14 [1.11, 1.17] | 1.12 [1.06, 1.18] |
| GenCast | HRES-t0 | 0.95 | 1.11 [1.09, 1.14] | 1.12 [1.08, 1.15] | 1.10 [1.02, 1.18] |
| GenCast | HRES-t0 | 0.99 | 1.03 [0.98, 1.08] | 1.03 [0.97, 1.10] | 1.03 [0.91, 1.16] |
| GenCast | Stations | 0.90 | 1.28 [1.16, 1.41] | 1.29 [1.17, 1.43] | 1.26 [1.13, 1.41] |
| GenCast | Stations | 0.95 | 1.41 [1.24, 1.62] | 1.41 [1.23, 1.61] | 1.38 [1.20, 1.60] |
| GenCast | Stations | 0.99 | 1.57 [1.23, 2.05] | 1.51 [1.19, 1.92] | 1.48 [1.16, 1.93] |
| IFS-ENS | ERA5 | 0.90 | 0.81 [0.79, 0.82] | 0.81 [0.78, 0.84] | 0.79 [0.75, 0.84] |
| IFS-ENS | ERA5 | 0.95 | 0.74 [0.71, 0.76] | 0.75 [0.71, 0.78] | 0.74 [0.68, 0.79] |
| IFS-ENS | ERA5 | 0.99 | 0.59 [0.55, 0.63] | 0.61 [0.55, 0.67] | 0.61 [0.53, 0.69] |
| IFS-ENS | HRES-t0 | 0.90 | 0.99 [0.97, 1.00] | 0.99 [0.96, 1.02] | 0.97 [0.92, 1.02] |
| IFS-ENS | HRES-t0 | 0.95 | 0.93 [0.91, 0.95] | 0.94 [0.90, 0.98] | 0.93 [0.87, 0.99] |
| IFS-ENS | HRES-t0 | 0.99 | 0.80 [0.77, 0.84] | 0.83 [0.76, 0.90] | 0.83 [0.74, 0.92] |
| IFS-ENS | Stations | 0.90 | 1.11 [1.03, 1.21] | 1.11 [1.02, 1.21] | 1.09 [1.00, 1.20] |
| IFS-ENS | Stations | 0.95 | 1.18 [1.06, 1.33] | 1.17 [1.05, 1.32] | 1.16 [1.03, 1.31] |
| IFS-ENS | Stations | 0.99 | 1.17 [0.94, 1.47] | 1.15 [0.93, 1.45] | 1.15 [0.92, 1.45] |

**Table S8.** Occurrence ratio of 12 h precipitation in 2025–26 over the US land domain, against the MRMS area mean on the 0.25° grid and the nearest MRMS pixel, with 98% intervals.

| System | Reference | q | 24 h | 72 h | 120 h |
| --- | --- | --- | --- | --- | --- |
| AIFS-ENS | MRMS area mean | 0.90 | 0.73 [0.70, 0.77] | 0.70 [0.67, 0.74] | 0.69 [0.66, 0.73] |
| AIFS-ENS | MRMS area mean | 0.95 | 0.78 [0.73, 0.82] | 0.74 [0.70, 0.78] | 0.72 [0.68, 0.77] |
| AIFS-ENS | MRMS area mean | 0.99 | 0.88 [0.81, 0.95] | 0.82 [0.75, 0.90] | 0.80 [0.72, 0.89] |
| AIFS-ENS | MRMS nearest pixel | 0.90 | 0.63 [0.60, 0.65] | 0.61 [0.58, 0.63] | 0.60 [0.57, 0.63] |
| AIFS-ENS | MRMS nearest pixel | 0.95 | 0.72 [0.68, 0.75] | 0.68 [0.64, 0.72] | 0.67 [0.63, 0.71] |
| AIFS-ENS | MRMS nearest pixel | 0.99 | 0.89 [0.82, 0.97] | 0.84 [0.76, 0.93] | 0.82 [0.73, 0.91] |
| IFS-ENS | MRMS area mean | 0.90 | 0.68 [0.65, 0.72] | 0.67 [0.64, 0.70] | 0.67 [0.64, 0.71] |
| IFS-ENS | MRMS area mean | 0.95 | 0.72 [0.68, 0.76] | 0.70 [0.66, 0.74] | 0.70 [0.65, 0.75] |
| IFS-ENS | MRMS area mean | 0.99 | 0.77 [0.72, 0.83] | 0.76 [0.69, 0.82] | 0.75 [0.68, 0.84] |
| IFS-ENS | MRMS nearest pixel | 0.90 | 0.59 [0.57, 0.62] | 0.59 [0.56, 0.61] | 0.59 [0.56, 0.62] |
| IFS-ENS | MRMS nearest pixel | 0.95 | 0.67 [0.63, 0.71] | 0.65 [0.61, 0.69] | 0.65 [0.61, 0.70] |
| IFS-ENS | MRMS nearest pixel | 0.99 | 0.79 [0.73, 0.86] | 0.78 [0.71, 0.85] | 0.78 [0.70, 0.87] |

# Supplementary Figures

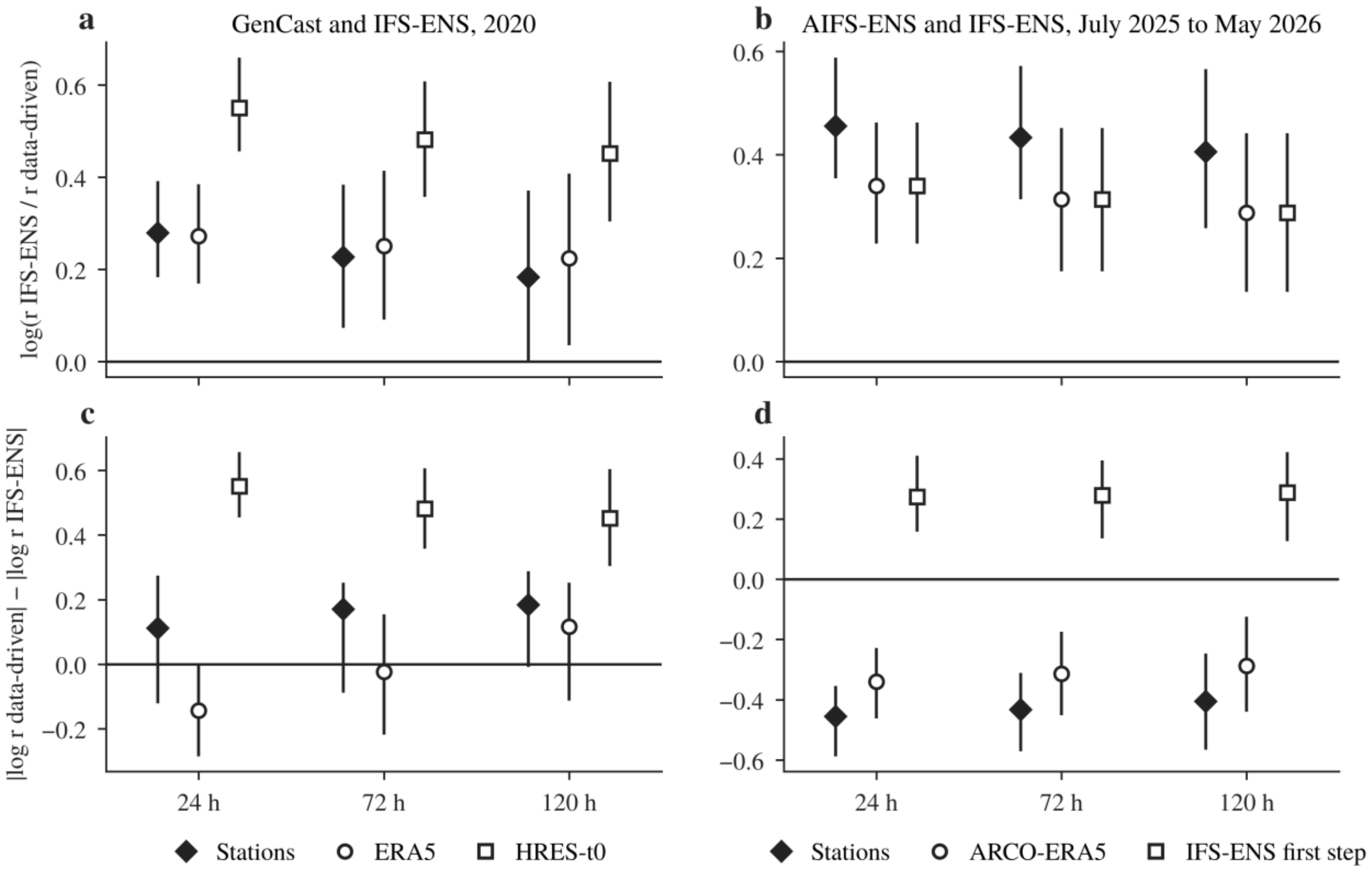

**Figure S1.** Paired contrasts on the matched station samples by lead time. (a), (b) Frequency contrast $\log(r_{\mathrm{IFS-ENS}}/r_{\mathrm{data-driven}})$. (c), (d) Calibration contrast $|\log r_{\mathrm{data-driven}}| - |\log r_{\mathrm{IFS-ENS}}|$. Bars are paired 98% intervals.

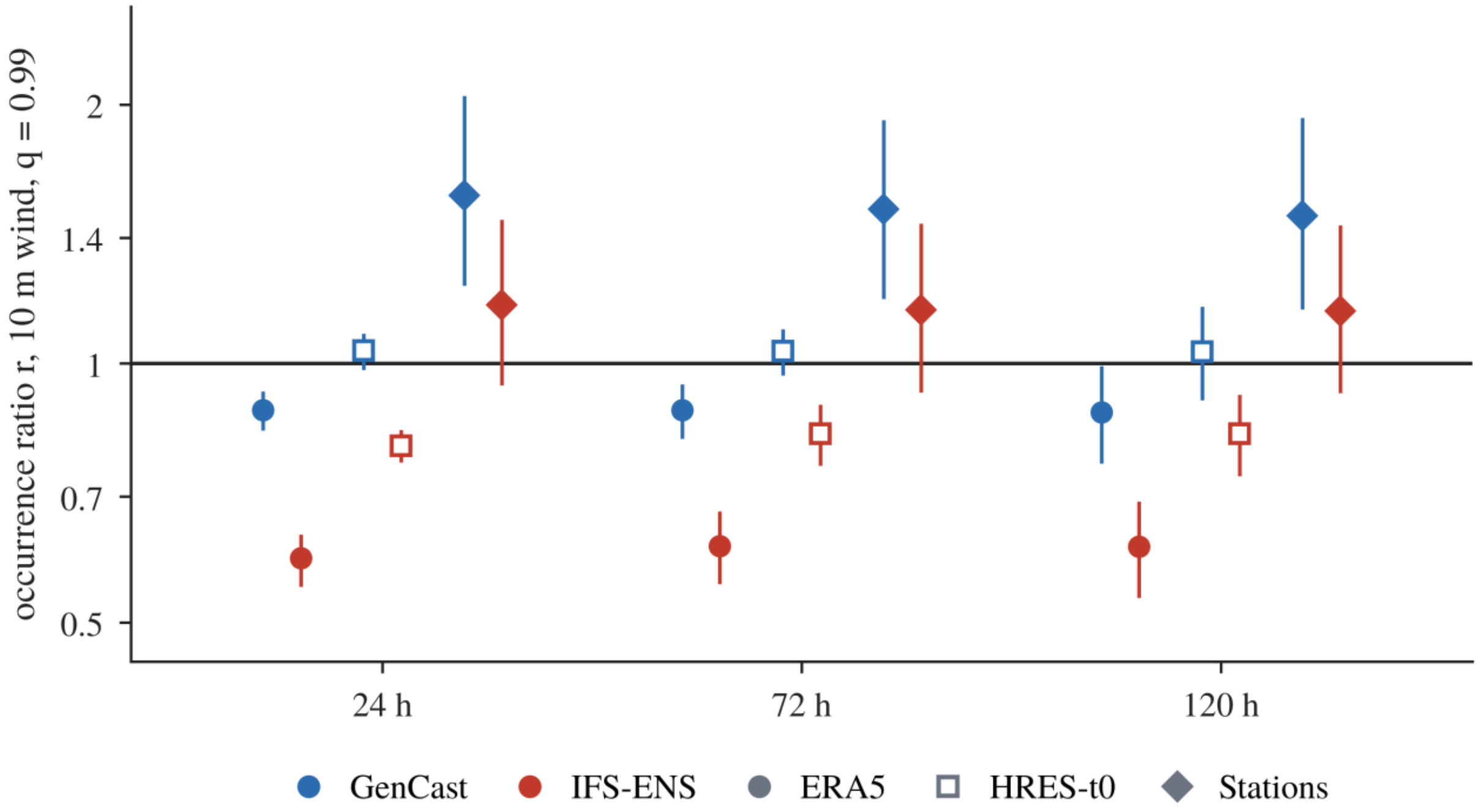

**Figure S2.** Occurrence ratio of 10 m wind speed in 2020 at q = 0.99 against ERA5, HRES-t0 and stations, with 98% intervals. In both gridded references, IFS-ENS predicts more exceedances than GenCast, and GenCast is closer to r = 1.

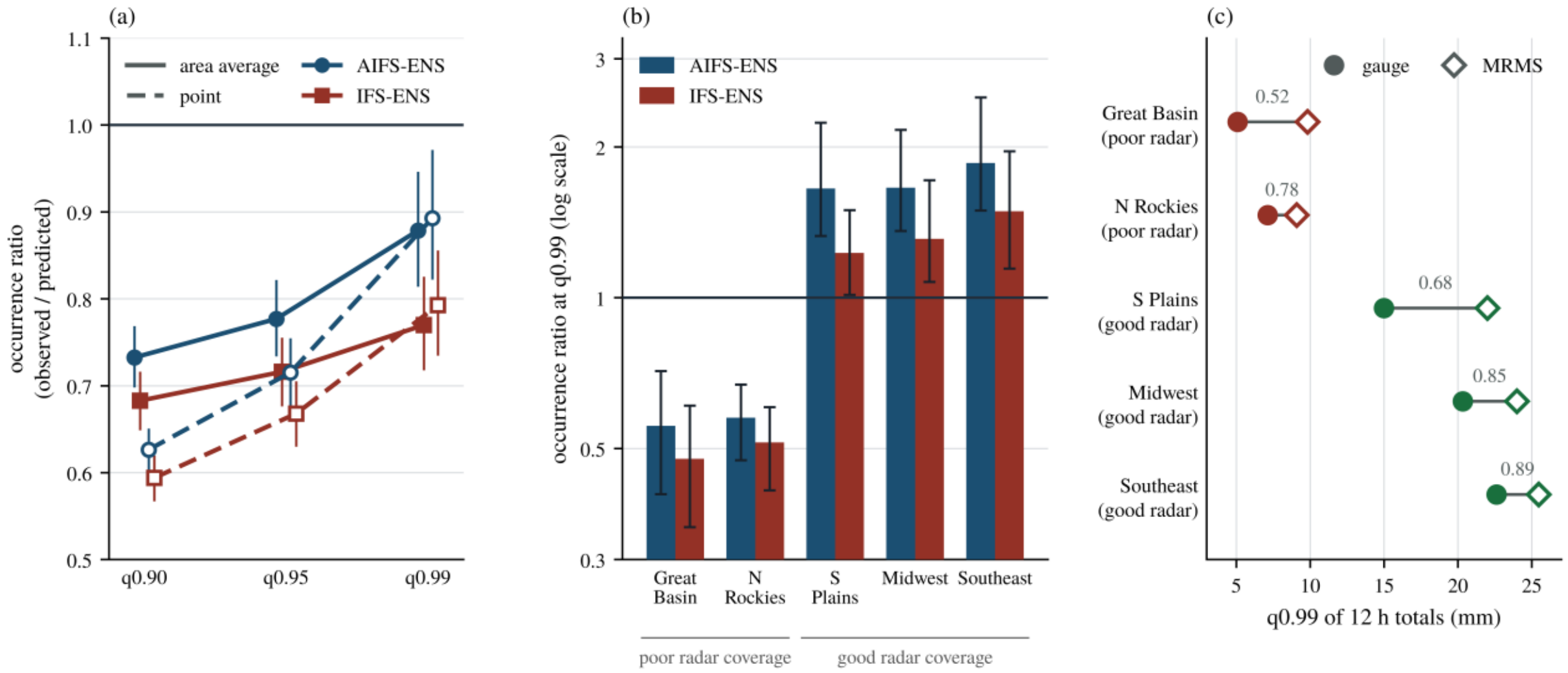

**Figure S3.** 12 h precipitation in 2025–26 at 24 h. (a) Occurrence ratio against the MRMS area mean and the nearest MRMS pixel, with 98% intervals. (b) Occurrence ratio at q = 0.99 in five regions, with 98% intervals from resampling 3 day blocks. (c) q = 0.99 of 12 h totals from rain gauges and from MRMS in the same regions, with the ratio of the two.

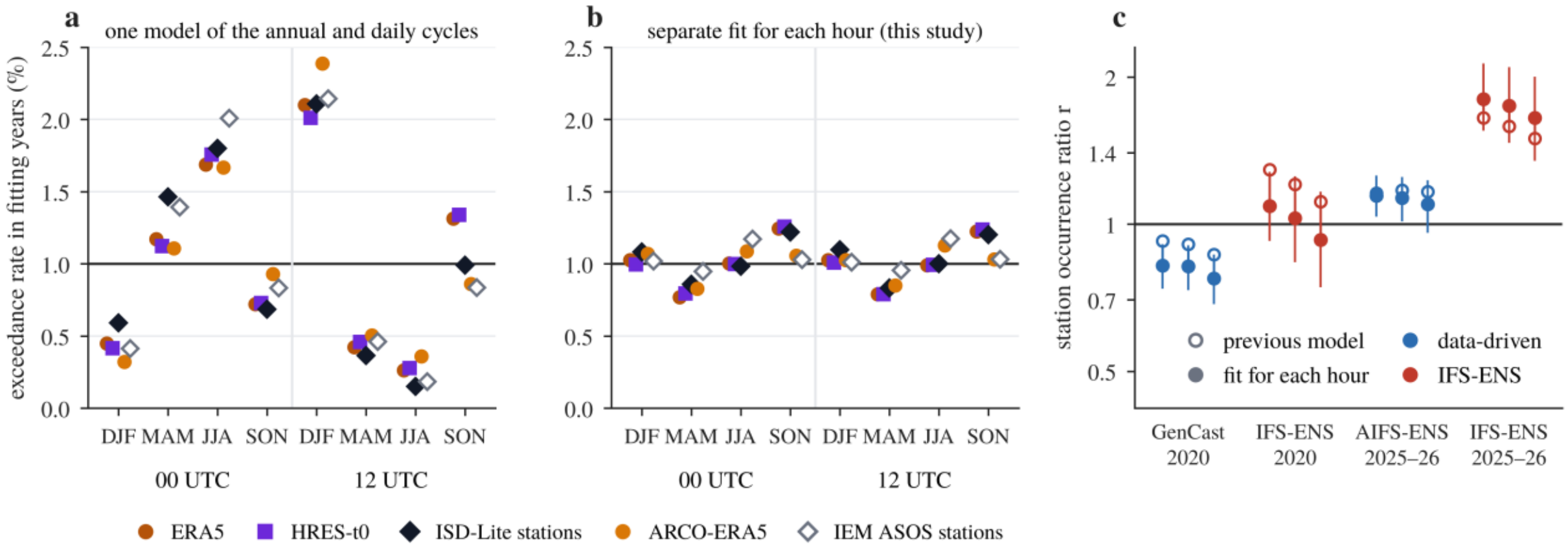

**Figure S4.** Threshold model. (a) Exceedance rate in the fitting years of the $q = 0.99$ temperature thresholds at 00 and 12 UTC by season, for one model that adds an annual and a daily cycle. (b) The same for a separate fit for each hour, used in this study. The target rate is 1%. (c) Station occurrence ratio at $q = 0.99$ with the two threshold models, at 24, 72 and 120 h from left to right, with 98% intervals for the fit for each hour. For 2025–26, both models use report times rounded to the hour.